\documentclass[preprint,11pt]{elsarticle}

\usepackage[utf8]{inputenc}
\usepackage[T1]{fontenc}
\usepackage{lmodern}
\usepackage{amsmath,amssymb}
\usepackage{graphicx}
\usepackage{booktabs,tabularx}
\usepackage{xcolor}
\usepackage{tikz}
\usetikzlibrary{positioning,fit,decorations.pathmorphing}
\usepackage[margin=2.2cm]{geometry}
\usepackage[hidelinks]{hyperref}
\usepackage{enumitem}
\setlist{itemsep=1pt,topsep=3pt}

\definecolor{navy}{HTML}{1F4E79}
\definecolor{rust}{HTML}{C55A11}
\definecolor{lightnavy}{HTML}{DEEAF6}
\definecolor{warnbg}{HTML}{FCF3E8}
\newcommand{\threatdiagram}[3]{%
\begin{tikzpicture}[
  q/.style={circle,draw=navy,fill=lightnavy,minimum size=1.15cm,font=\scriptsize,align=center,inner sep=1pt},
  a/.style={circle,draw=rust,fill=warnbg,minimum size=1.15cm,font=\scriptsize,align=center,inner sep=1pt},
  s/.style={circle,draw=gray,fill=gray!15,minimum size=1.15cm,font=\scriptsize,align=center,inner sep=1pt}]
\node[q] (q0) at (0,0)   {q0\\THYAO};
\node[q] (q1) at (1.8,0) {q1\\ASELS};
\node[q] (q2) at (3.6,0) {q2\\GARAN};
\node[q] (q3) at (5.4,0) {q3\\KCHOL};
\node[q] (q4) at (7.2,0) {q4\\BIMAS};
\node[a] (a0) at (3.6,-2.2) {a0};
\node[a] (a1) at (5.4,-2.2) {a1};
\node[s] (s0) at (7.2,-2.2) {#3};
\draw[navy,thick] (q0)--(q1)--(q2)--(q3)--(q4);
\draw[rust,thick] (a0)--(a1);
\draw[rust,very thick,decorate,decoration={snake,amplitude=1.5pt,segment length=6pt}] (a0)--(q2)
   node[midway,left,font=\small\bfseries,text=rust,xshift=-3pt]{ZZ};
\draw[gray,dashed] (a1)--(s0); \draw[gray,dashed] (q4)--(s0);
\node[draw=navy,dashed,rounded corners,fit=(q0)(q4),inner sep=5pt,
      label={[font=\small,text=navy]above:#1}] {};
\node[draw=rust,dashed,rounded corners,fit=(a0)(a1),inner sep=5pt,
      label={[font=\small,text=rust]below:#2}] {};
\end{tikzpicture}}

\journal{Computers \& Security}

\begin{document}

\begin{frontmatter}

\title{NeighborSteer and Sentinel-Q: Targeted Crosstalk Attacks on Quantum Portfolio Optimization in Multi-Tenant Quantum Clouds and a Layered Defense}

\author[itu]{Nihat Guliyev}
\ead{guliyevn24@itu.edu.tr}
\author[itu]{Emil Huseynov}
\ead{huseynove21@itu.edu.tr}
\affiliation[itu]{organization={Department of Computer Engineering, Faculty of Computer and Informatics Engineering, Istanbul Technical University},
            city={Istanbul},
            postcode={34469},
            country={T\"urkiye}}

\begin{abstract}
Quantum cloud providers intend to allow multiple users to run jobs on the same processor at the same time, which gives a malicious co-tenant new ways to attack. We introduce NeighborSteer, an attack in which the adversary uses ZZ crosstalk from its own qubits to push a Quantum Approximate Optimization Algorithm (QAOA) portfolio optimizer toward a stock it picks, without ever modifying the victim's circuit or data. We ran noisy simulations using calibration data from three IBM devices. The targeted stock was included in 97\% of the selected portfolios, compared with 62\% without the attack, and the results still stayed within the range of ordinary run-to-run fluctuation. As a defense, we propose Sentinel-Q, which brings together three mechanisms: classical verification of every sample, execution across multiple qubit placements paired with a per-asset test, and sentinel qubits that use secret echo flips. Classical verification on its own nearly eliminated the steering effect for portfolios of up to six assets, and the per-asset test detected 73\% of the stealthy attacks at a 5\% false-positive rate.
\end{abstract}


\end{frontmatter}

% =====================================================================
\section{Introduction}\label{sec:intro}

Quantum computers remain scarce and costly, so most users reach them through a cloud service. Since a single job seldom needs every qubit on a modern chip, several groups have suggested running jobs from different users side by side on separate regions of the processor, an approach known as multi-programming \citep{q462}. The problem is that these regions are not truly isolated. Neighboring superconducting qubits still interact through crosstalk, and prior work has already exploited this to inject faults into, or slow down, other users' programs \citep{ashsaki2020,q1078,q1711,q1070}. In most of these studies the attacker degrades the victim's results, and the damage is reported on benchmark circuits using generic metrics such as the error rate or the total variation distance (TVD).

We consider a different kind of damage. Portfolio selection is among the most frequently cited applications of near-term quantum optimization: every asset maps to one qubit, the problem has a natural quadratic unconstrained binary optimization (QUBO) form, and Agliardi et al.~\citep{q1263} have already run such a problem on 109 qubits of an IBM processor. For a workload like this, random errors are not the main threat. An attacker stands to gain far more by biasing the answer in a direction it picks itself, for instance toward a stock it already owns or intends to front-run \citep{q254}.

Two questions follow from this. Can a tenant sitting next to the victim use crosstalk to steer a quantum portfolio optimizer toward a chosen asset, while keeping the change small enough to pass as ordinary noise? If so, can the victim or the provider detect or block it at a reasonable cost? In answering them, this paper makes the following contributions.
\begin{itemize}
\item \textbf{NeighborSteer, a targeted crosstalk attack.} During each cost layer of the Quantum Approximate Optimization Algorithm (QAOA), the attacker applies a small ZZ phase to the victim qubit that encodes the target asset. The sign of this phase in each layer is chosen by testing patterns on a surrogate problem built from the attacker's own random data, so neither the victim's data nor its circuit parameters are needed.
\item \textbf{An evaluation with device-calibrated noise.} With noise taken from the calibration data of three IBM devices, the target asset appears in 97\% of the decoded portfolios instead of 62\%. The TVD between attacked and clean runs (0.084) is still smaller than the typical gap between two clean runs on different qubits.
\item \textbf{Sentinel-Q, a three-layer defense:} classical checking of every sample (D1), execution on several placements with a comparison of per-asset selection rates (D2), and sentinel qubits with secret echo flips (D3). For each layer we report its effect and its cost, including the cases in which it fails.
\item \textbf{The decoding rule as a security choice.} How QAOA samples are reduced to one answer turns out to matter for security. The same output is easy to steer when the most frequent sample is taken, and very hard to steer when the cheapest sample is taken.
\end{itemize}

% =====================================================================
\section{Crosstalk, Multi-Tenancy and Integrity in Quantum Clouds}\label{sec:related}

\paragraph{Attacks on shared quantum hardware}
One of the first works to frame crosstalk as a security issue was that of Ash-Saki et al.~\citep{ashsaki2020}. Measuring IBM devices, they found crosstalk errors comparable in size to gate errors and showed that a co-located program could exploit them for fault injection or denial of service. Fault-injection attacks were later organized into a taxonomy by Xu et al.~\citep{q470}, while Bajpayee and Mukherjee~\citep{q91} placed four crosstalk patterns, written as malicious circuits, next to Grover's algorithm, Simon's algorithm and quantum teleportation. Reset operations \citep{q345,q1676} and mid-circuit measurements \citep{q1713} have since been shown to open further channels.

Later attacks move closer to realistic settings. In the work of Upadhyay and Ghosh~\citep{q88}, the attacker occupies a few key qubits, which pushes the victim onto worse qubits and forces extra SWAP gates. Hawley and Shyu~\citep{q427} hide a crosstalk payload inside an innocent-looking Deutsch--Jozsa circuit that survives compiler optimization, whereas Xu and Szefer~\citep{q735} exploit the gap between the pulse a user declares and the one actually executed. Shubha and Farheen~\citep{q1056} simulate an attacker that only drives its own qubits. In their simulations an attacker-first pulse clearly biases a single-qubit quantum coin flip but barely affects a classifier circuit. To catch such attacks, the authors propose ``canary'' circuits on idle qubits. Real cloud hardware has been targeted in three recent studies. QubitVise \citep{q1078} places attacker circuits on both sides of the victim on Rigetti devices. Using nothing but X and CNOT gates, Campbell~\citep{q1070} injects faults on IBM Eagle processors and observes mostly phase errors that stay within two hops. QubitHammer \citep{q1711} goes further and lets an ordinary user alter another tenant's qubit states with a TVD of up to 0.938, even across a physical buffer. Except for the biased coin flip in \citep{q1056}, all of these attacks degrade the result, and none of them attempts to drive a real application toward an output of the attacker's choosing.

\paragraph{Side channels and fingerprinting}
Crosstalk is also a source of information leakage, on the chip as well as in the readout circuitry \citep{q289,q464}. Users, too, can benefit from the same kind of statistics. Li et al.~\citep{q990} determine which device ran a job by looking at the outputs of a quantum neural network, and QuanGuard \citep{q1181} checks the observed results of a probe circuit against the calibration-based prediction to expose a provider that runs jobs on hardware other than the one promised. We adopt this expected-versus-observed comparison, but point it at a neighbor rather than at the provider.

\paragraph{Untrusted compilers and Trojans}
A taxonomy of quantum Trojans is given by Das and Ghosh \citep{q287}. Another study by the same authors \citep{q126} is the closest to ours. It shows that an untrusted compiler can insert gates into QAOA circuits and cut the Max-Cut approximation ratio by as much as 50\%. Although they note that a Trojan in a portfolio optimizer could alter the asset allocation, they measure only the drop in quality, and their attacker must control the compiler. NeighborSteer leaves the compiled circuit untouched, so neither circuit-inspection detectors nor secure compilation schemes \citep{q1097} can catch it.

\paragraph{Defenses}
Proposed defenses broadly come in three kinds. Isolation is the first. SHARE \citep{q462} partitions the chip among programs and pads crosstalk-prone links with extra qubits, and crosstalk-aware compilers such as CAMEL \citep{q383} schedule gates to reduce accidental crosstalk. Yet the QubitHammer authors report that physical distance did not stop their attack \citep{q1711}. A second line of work protects confidentiality, for example through local differential privacy against crosstalk-based inference \citep{q1099}, dynamic pulse switching \citep{q156}, delegated variational algorithms and QAOA built on homomorphic encryption or a quantum one-time pad \citep{q108,q1019}, and QAOA variants that conceal the cost layer \citep{q1833}. Such schemes keep the computation private, but they do not guarantee that the answer is correct. The third kind verifies results. With zkQML \citep{q1829}, a classical client can confirm that a cloud QML inference matches a committed model up to a noise tolerance, although the scheme targets machine-learning inference and requires a zero-knowledge proof for each result. Crosstalk fault injection also appears among the main hardware threats in recent surveys \citep{q1122,q70}.

\paragraph{Quantum portfolio optimization}
Kılıç and Erkalkan~\citep{q1770} released a reproducible QUBO-QAOA benchmark for portfolio selection and observed that feasible portfolios require top-$M$ post-processing. Song et al.~\citep{q1807} preselect assets with an Ising-machine-based method, while Agliardi et al.~\citep{q1263} pair a sampling-based CVaR variational algorithm with classical local search and achieve a 0.49\% optimality gap on 109 IBM qubits. In all of these papers, decoding and post-processing are tuned purely for solution quality. None of them examines how those choices interact with an attack.

\paragraph{Lessons from classical shared hardware}
Classical clouds faced much the same problems with shared hardware. Co-tenants on multi-tenant FPGAs leak data through power side channels \citep{q946} and can be kept apart through secure deployment \citep{q1492}. On CPUs, cache side-channel attacks can now also be detected at run time \citep{q179}. Co-location remains practical for attackers in public clouds \citep{q728}, but threat-aware placement policies can break co-residency \citep{q1534}. Rowhammer is probably the nearest classical analogue of crosstalk attacks, and Zhang and Iliev~\citep{q1469} counter it with canary cells that detect hammering where it happens. In the classical world, then, isolation, changing placement and local sensors are used together. Quantum work has focused mostly on isolation, the canary circuits of \citep{q1056} being an early exception. Sentinel-Q borrows the other two ideas, with D2 built on placement and D3 on local sensing.

As far as we can tell, no prior work uses crosstalk to push a quantum application toward an attacker-chosen result, and none examines the decoding rule from a security standpoint. Our sentinels are closest in spirit to the canary circuits of Shubha and Farheen~\citep{q1056}, which, however, were not designed to withstand an attacker who knows they are there.

% =====================================================================
\section{NeighborSteer and the Sentinel-Q Defense}\label{sec:method}

\subsection{System and threat model}\label{sec:threat}

\begin{figure}[t]
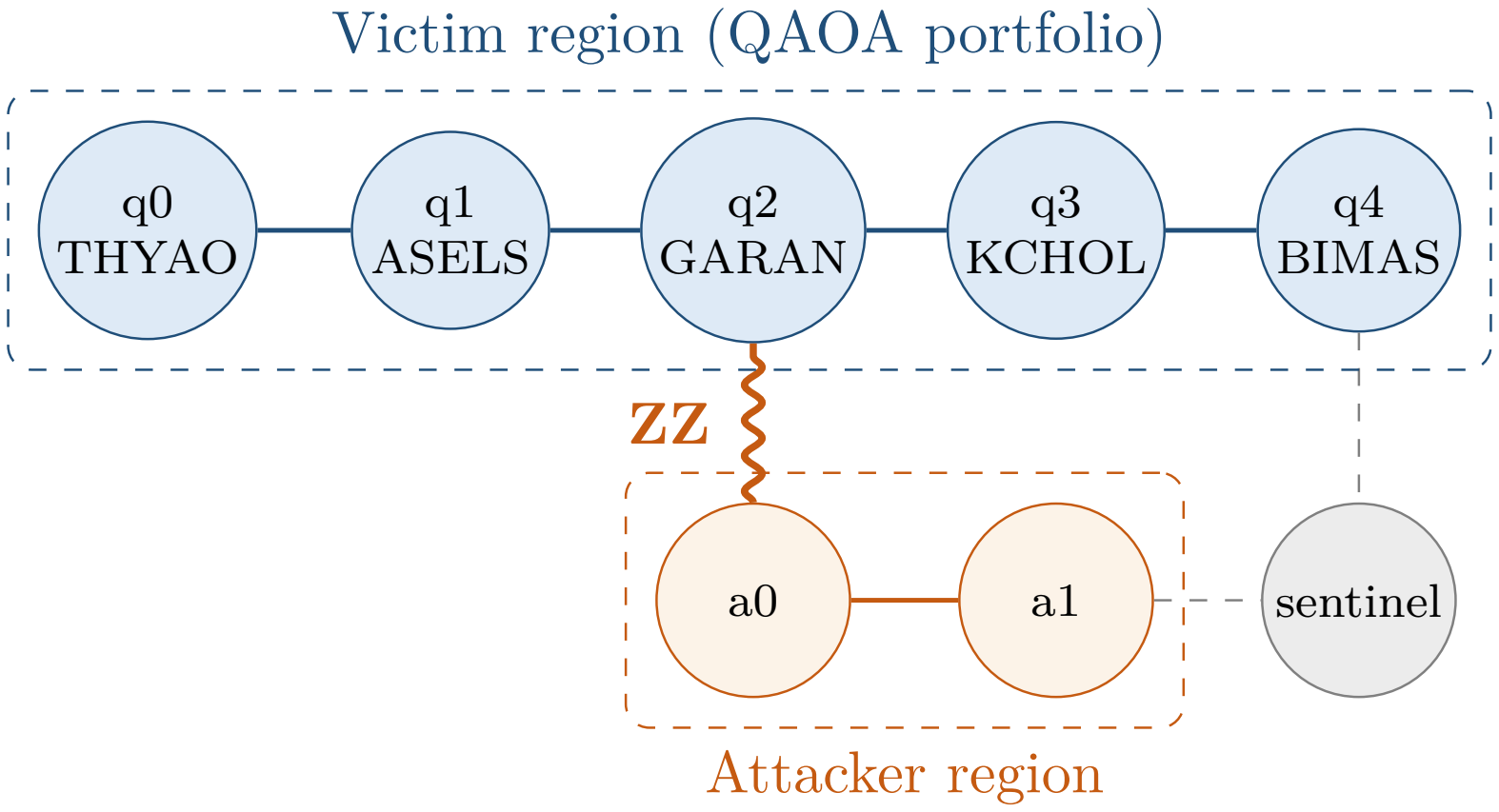

\centering
\resizebox{0.6\linewidth}{!}{\threatdiagram{Victim region (QAOA portfolio)}{Attacker region}{sentinel}}
\caption{Threat model (illustrative asset names). The attacker's qubit $a_0$ is next to the victim qubit of the target asset (GARAN) and adds a ZZ phase during the victim's cost layers. A sentinel qubit in the buffer shares a coupler with the attacker.}
\label{fig:threat}
\end{figure}

The setting we consider is sketched in Fig.~\ref{fig:threat}. A provider executes jobs from several users concurrently on one superconducting chip. On the victim side is a bank or fund that runs QAOA to pick $B$ out of $n$ assets, with one qubit per asset. A measured 1 on a qubit means that the corresponding asset is bought. The attacker is an ordinary customer of the same provider, and we make the following assumptions about it.
\begin{itemize}
\item \emph{Placement.} It can obtain qubits adjacent to the victim qubit of the target asset, e.g., by resubmitting jobs or by occupying well-connected qubits as in \citep{q88}.
\item \emph{Knowledge.} It knows the problem size, the number of QAOA layers $p$, the usual parameter schedule, and which qubit holds which asset. This last point is admittedly a strong assumption, although crosstalk side channels can reveal this kind of information \citep{q289}. The victim's market data, trained parameters and results remain unknown to it.
\item \emph{Action.} With nothing but its own gates, it can vary the ZZ phase it imposes on neighboring qubits and time it to the victim's layers, much like the gate-only hammering in \citep{q1070}.
\end{itemize}
The attacker has no way to read or modify the victim's circuit, compiler or classical post-processing. We take the provider to be honest, though not necessarily aware of the attack, and able to deploy the defenses described below. Finally, we assume that multi-tenant execution will become available in the near future, since today's public quantum clouds still mostly run one job at a time.

\subsection{The victim: QAOA portfolio optimization}\label{sec:victim}

Given expected returns $\mu$, a covariance matrix $\Sigma$, a risk-aversion factor $q$ and a budget $B$, the victim minimizes
\begin{equation}
f(x) = q\,x^{\top}\Sigma x - (1-q)\,\mu^{\top}x + \lambda\Big(\sum_i x_i - B\Big)^2,\qquad x\in\{0,1\}^n,
\label{eq:qubo}
\end{equation}
where $\lambda$ penalizes portfolios that do not contain exactly $B$ assets. With $x_i=(1-Z_i)/2$ the cost becomes an Ising Hamiltonian $H_C=\sum_i h_i Z_i+\sum_{i<j}J_{ij}Z_iZ_j$. A QAOA circuit with $p$ layers prepares
\begin{equation}
|\boldsymbol\gamma,\boldsymbol\beta\rangle = \prod_{k=1}^{p} e^{-i\beta_k\sum_i X_i}\,e^{-i\gamma_k H_C}\,|+\rangle^{\otimes n},
\end{equation}
and a classical optimizer tunes $\boldsymbol\gamma$ and $\boldsymbol\beta$, after which the trained circuit is executed $S$ times. Because QAOA returns a whole set of samples rather than a single answer, the victim needs a rule for reducing them to one portfolio. We consider three rules used in practice. \textbf{MF} picks the most frequent sample that satisfies the budget. \textbf{Top-$M$}, following Kılıç and Erkalkan~\citep{q1770}, picks the cheapest of the $M=5$ most frequent feasible samples. \textbf{BoS} (best of samples) evaluates the cost of every feasible sample and keeps the cheapest.

\subsection{NeighborSteer}\label{sec:attack}

\paragraph{How the attack works}
ZZ crosstalk between the attacker qubit $a$ and the victim qubit $t$ can be written as $R_{ZZ}(\theta)=e^{-i\frac{\theta}{2}Z_aZ_t}$. When the attacker holds its qubit in $|0\rangle$ or $|1\rangle$, this reduces to a phase $R_Z(\pm\theta)$ on the target, which amounts to a small extra local field on asset $t$ inside the cost layer. The mixer that follows converts phases into probability changes, so a small phase after each cost layer suffices to shift how often asset $t$ is selected. For a residual coupling $\xi$ and a layer duration $\tau$, the phase per layer is $\theta=2\pi\xi\tau$; for instance, $\xi=40$~kHz and $\tau=4~\mu$s give $\theta\approx1$~rad.

\paragraph{Finding a pattern without the victim's data}
Whether a phase in a given layer raises or lowers the selection probability depends on the layer, so the attacker works with a pattern $s\in\{-1,0,+1\}^p$. The sign is set by the state of its own qubit, and 0 means that nothing is added in that layer. To pick $s$, the attacker generates a portfolio problem of the same size from random data, trains QAOA on it from the same linear-ramp starting point, and keeps the pattern that most increases the selection probability of non-optimal assets. With $n=6$ and $p=3$ the result is $s=(-1,0,+1)$, which means that the attacker flips its qubit between the first and the last layer. Because QAOA instances trained from the same schedule converge to similar parameters, the pattern transfers to victim problems the attacker has never seen (Section~\ref{sec:e1}).

\paragraph{Staying hidden}
The attacker chooses $\theta$ small enough that the change in the victim's output stays within the differences the victim already sees between runs on different qubits or on different days. We refer to this range as the \emph{hiding window}.

\subsection{Sentinel-Q}\label{sec:defense}

\paragraph{D1: checking every sample}
Every sample is a candidate portfolio whose cost $f(x)$ can be computed on an ordinary computer in microseconds. Rather than trusting the most frequent sample, D1 evaluates all feasible samples and returns the cheapest. Beating D1 would require the attacker to remove the true optimum from the samples altogether, which calls for a much stronger push. D1 is weakest when the number of feasible portfolios is large relative to the number of shots, since the optimum may then never be sampled.

\paragraph{D2: several placements and a per-asset test}
In D2 the job is executed on $k$ randomly chosen placements. An attacker that relies on adjacency to the victim can sit next to at most one of them. For each placement $j$ and asset $i$ we compute the selection rate $m_{j,i}$, i.e., the fraction of shots with $x_i=1$, and the score
\begin{equation}
T=\max_{i,j}\;\big|\,m_{j,i}-\operatorname{median}_{j'}\,m_{j',i}\big|.
\label{eq:d2}
\end{equation}
D2 raises an alarm when $T$ exceeds a threshold calibrated on clean runs for a chosen false-alarm rate. We also tried a simpler score, the largest TVD between two placements. As Section~\ref{sec:e4} shows, it does not work.

\paragraph{D3: sentinel qubits with random echoes}
Idle buffer qubits usually separate the regions of two users, and D3 turns them into sensors. Each sentinel runs a Ramsey sequence: a Hadamard gate, a wait for the duration of the job, a second Hadamard gate and a measurement. With readout error $r_o$, dephasing factor $D=e^{-T_{\mathrm{job}}/T_2}$ and accumulated phase $\Phi$, the probability of reading 1 is
\begin{equation}
P(1)=r_o+(1-2r_o)\,\frac{1-D\cos\Phi}{2}.
\label{eq:ramsey}
\end{equation}
In the absence of an attack $\Phi\approx0$, because static couplings are calibrated away. An attacker that adds $r\theta s_k$ in layer $k$, where $r$ is its coupling to the sentinel relative to its coupling to the target, produces $\Phi=r\theta\sum_k s_k$. The attacker can easily avoid this, because the learned pattern $(-1,0,+1)$ sums to zero. Fixed canary circuits \citep{q1056} have the same weakness. Sentinel-Q therefore flips each sentinel with secret $X$ gates between layers. Each flip multiplies the phase of a layer by a secret sign $\varepsilon_k\in\{\pm1\}$, giving $\Phi=r\theta\sum_k\varepsilon_k s_k$, and an attacker that does not know $\varepsilon$ cannot cancel its own phase. With $m$ sentinels on independent schedules, the probability that at least one of them sees a nonzero phase from the learned pattern is $1-2^{-m}$ per job.

\paragraph{Using the layers together}
D1 is cheap and can stay on permanently. D3 can likewise run in every job, because it uses qubits that would otherwise sit idle and is measured together with the victim. D2 multiplies the shot count by $k$, so we suggest running it as a random audit on a fraction of the jobs.

% =====================================================================
\section{Analysis of the Proposed Solution}\label{sec:analysis}

\subsection{Experimental setup}\label{sec:setup}

All experiments were run in simulation with Qiskit~2.6 and the density-matrix simulator of Qiskit Aer~0.18, and no real device was attacked. Table~\ref{tab:setup} lists the settings. A separate noise model is built for each placement. For every run we draw fresh physical qubits from the IBM Brisbane, Kyiv and Sherbrooke calibration snapshots that ship with qiskit-ibm-runtime, and use their single-qubit errors, readout errors and $T_1$/$T_2$ times along with a two-qubit error from the same device. Redrawing qubits in this way reproduces the natural variation across placements and calibration days. Each $R_{ZZ}$ term of the victim counts as two two-qubit gates. We do not model SWAP overhead or idle noise, so the victim's circuit is somewhat cleaner than it would be on real hardware. The attacker's crosstalk term carries no gate error. Readout errors are applied to the final distribution, and shots are sampled from the exact noisy distribution. The code and data are available from the authors.

\begin{table}[t]
\centering\small
\caption{Simulation settings.}
\label{tab:setup}
\begin{tabularx}{\linewidth}{@{}l X@{}}
\toprule
Victim & mean-variance QUBO, $n=6$, $B=3$, $q=0.5$; QAOA with $p=3$, linear-ramp start, COBYLA on the noiseless expected cost \\
Market data & synthetic two-factor model, 12 instances (seeds 1--12); one random non-optimal target asset per instance \\
Noise & 6 placements per instance, 2 on each of Brisbane, Kyiv and Sherbrooke; median two-qubit error 0.75--1.15\% \\
Attack & ZZ, $\theta\in\{0,0.2,\dots,1.4\}$ rad per layer, learned pattern $(-1,0,+1)$; ZX control of equal strength \\
Shots & 4096 per job (256--4096 in E3 and E5) \\
Scaling (E3) & $n\in\{4,6,8,10\}$, $B=n/2$, 6 instances each \\
\bottomrule
\end{tabularx}
\end{table}

\subsection{E1: Steering the portfolio}\label{sec:e1}

\begin{figure}[t]
\centering
\includegraphics[width=0.43\linewidth]{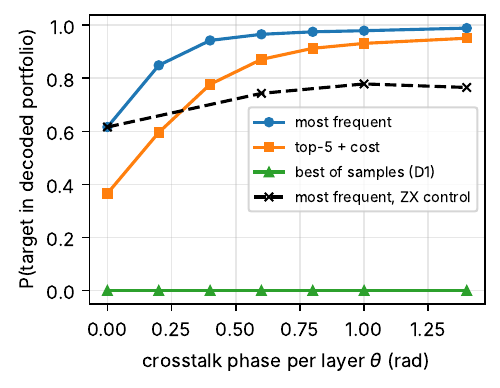}\hfill
\includegraphics[width=0.43\linewidth]{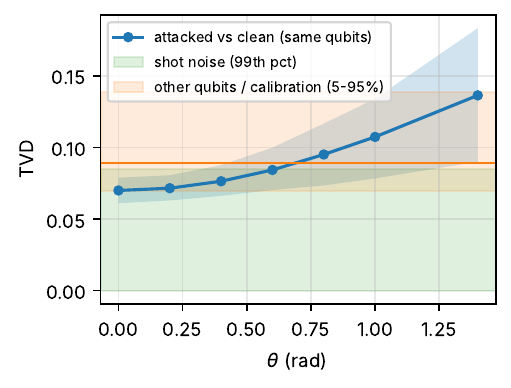}
\caption{Left (E1): share of decoded portfolios that contain the attacker's target asset. Right (E2): TVD between an attacked and a clean run (line: mean, band: 10--90\%), compared with shot noise (green) and with clean runs on other placements or calibrations (orange, line: median). $n=6$, 4096 shots, 72 instance--placement pairs.}
\label{fig:e1e2}
\end{figure}

Fig.~\ref{fig:e1e2} (left) shows how often the target asset ends up in the decoded portfolio. With no attack, MF decoding includes it in 62\% of the cases, not far from the 50\% one would expect when three of six assets are chosen. Under NeighborSteer the share climbs to 85\% at $\theta=0.2$, 94\% at $\theta=0.4$, 97\% at $\theta=0.6$ and 99\% at $\theta=1.4$. Top-$M$ decoding is steered too, from 37\% to 87\% at $\theta=0.6$. As a control, we replaced the ZZ term with a ZX term of equal strength, which rotates the target qubit rather than adding a phase. The share then reaches only 74--78\% and levels off, which supports our view that the phase is what drives the attack.

The per-shot effect, however, is small. The probability of selecting the target rises by only $0.046\pm0.017$ at $\theta=0.6$ and $0.067\pm0.022$ at $\theta=1.0$, yet MF decoding amplifies this small shift into a large one. With noise and only three layers, QAOA spreads its probability over many feasible portfolios of similar frequency, so a slight push decides which of them comes out on top. This is also why MF almost never returns the true optimum (1.3\% of the runs without attack, 0.1\% at $\theta=0.6$). BoS behaves quite differently: it returned the true optimum in every run and never included the target, regardless of $\theta$ (see also Section~\ref{sec:e3}).

\subsection{E2: Is the attack visible?}\label{sec:e2}

A careful victim might compare a result against an earlier run and look for large differences. Fig.~\ref{fig:e1e2} (right) plots the TVD between an attacked and a clean run on the same placement, each sampled with 4096 shots, together with two reference levels. Shot noise alone makes two clean runs on the same qubits differ by 0.070 on average (99th percentile 0.085). Across placements or calibrations, clean runs differ by 0.089 in the median, with a 5--95\% range of 0.069--0.139. The attacked run sits 0.076 away from the clean one at $\theta=0.4$ and 0.084 away at $\theta=0.6$, below the median natural difference. Only above $\theta\approx0.8$ (0.095) does the attack become visible on average, and it is clear at $\theta=1.4$ (0.136). The hiding window thus extends to at least $\theta=0.6$, where MF decoding is already steered in 97\% of the runs. Simply checking that the output resembles that of an earlier run would not let a victim tell the attack apart from normal drift.

\subsection{E3: How far D1 protects}\label{sec:e3}

\begin{figure}[t]
\centering
\includegraphics[width=0.43\linewidth]{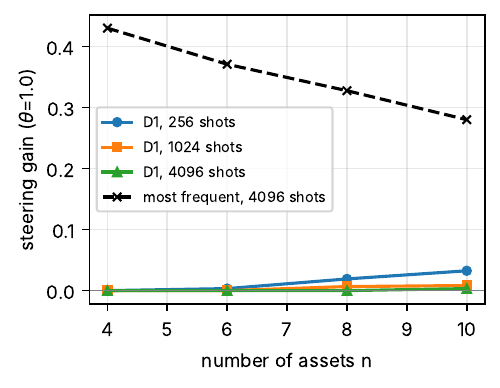}\hfill
\includegraphics[width=0.43\linewidth]{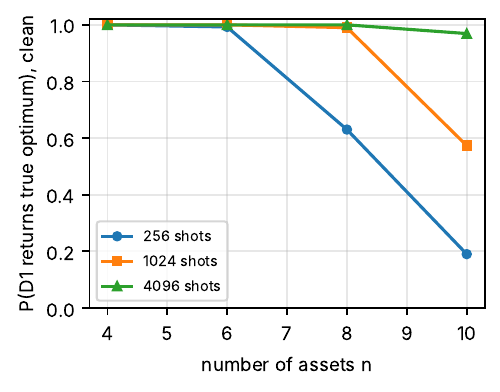}
\caption{E3. Left: steering gain (share of decoded portfolios containing the target with and without attack, $\theta=1.0$) for D1 with three shot budgets and for MF decoding. Right: probability that D1 returns the true optimum in clean runs.}
\label{fig:e3}
\end{figure}

Fig.~\ref{fig:e3} varies the problem size. Against MF decoding, the attack's gain at $\theta=1.0$ falls from 0.43 for $n=4$ to 0.28 for $n=10$, yet the attack still succeeds most of the time: at $n=10$, MF includes the target in 83\% of the runs versus 55\% without the attack. Under D1 the gain is zero or nearly zero (below 0.005) for $n\le6$ at every shot budget we tried. D1 begins to weaken once the optimum no longer always shows up among the samples. With 256 shots it recovers the true optimum in only 63\% of the clean runs at $n=8$ and 19\% at $n=10$, and some steering returns. At $n=10$ the share of portfolios containing the target rises from 15.3\% to 18.6\% with 256 shots and from 7.3\% to 8.2\% with 1024 shots. With 4096 shots, D1 still finds the optimum in 97\% of the clean runs at $n=10$, and the gain stays below 0.01. D1 therefore makes a strong and cheap first layer, but only while the number of shots is large compared with the number of feasible portfolios. Real portfolios are far larger than ours, which is why detection is needed as well.

\subsection{E4: Detection with several placements (D2)}\label{sec:e4}

\begin{figure}[t]
\centering
\includegraphics[width=0.43\linewidth]{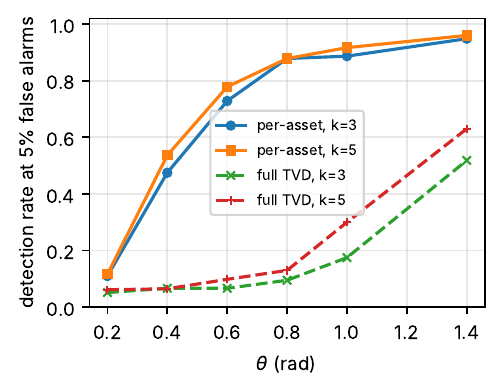}\hfill
\includegraphics[width=0.43\linewidth]{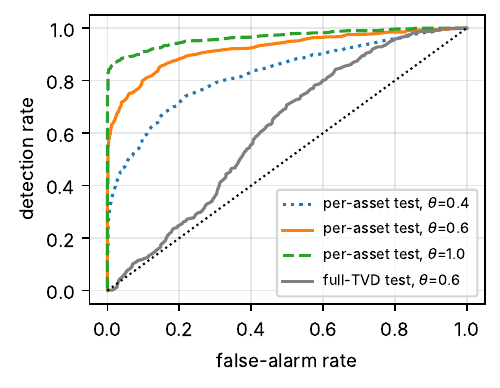}
\caption{E4 (D2). Left: detection rate at a 5\% false-alarm rate for the per-asset test (Eq.~\ref{eq:d2}) and for a test based on the full TVD, with $k=3$ and $k=5$ placements. Right: ROC curves for $k=3$. 600 clean and 600 attacked trials per point.}
\label{fig:e4}
\end{figure}

In each D2 trial, $k$ placements are drawn at random from the six placements of an instance, and the attacker sits next to one of them. As Fig.~\ref{fig:e4} shows, the simple test based on the largest TVD between placements fails inside the hiding window. At 5\% false alarms it catches only 7\% of the attacks at $\theta=0.6$ (AUC 0.61) and needs $\theta=1.4$ to reach 52\%. The reason is the same as in E2: over 64 possible outcomes, placement-to-placement differences outweigh the change caused by the attack. The per-asset test in Eq.~(\ref{eq:d2}) targets instead the quantity the attack must change, namely the selection rate of one asset. Because each such rate is computed from all shots, its shot noise is much lower. With $k=3$ the test detects 48\% of the attacks at $\theta=0.4$, 73\% at $\theta=0.6$ (AUC 0.92) and 88--95\% for $\theta\ge0.8$. Going from three to five placements helps only slightly (78\% at $\theta=0.6$). Even at a 1\% false-alarm rate, the per-asset test detects 62\% at $\theta=0.6$ and 82\% at $\theta=0.8$. D2 is effective precisely in the range where the attack is invisible to simple checks, though each audit costs $k$ times the shots.

\subsection{E5: Sentinel qubits against an evasive attacker (D3)}\label{sec:e5}

\begin{figure}[t]
\centering
\includegraphics[width=0.43\linewidth]{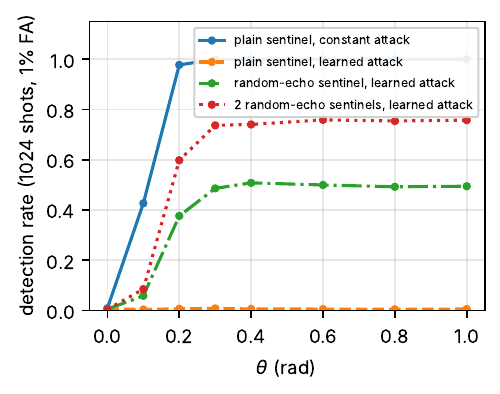}\hfill
\includegraphics[width=0.43\linewidth]{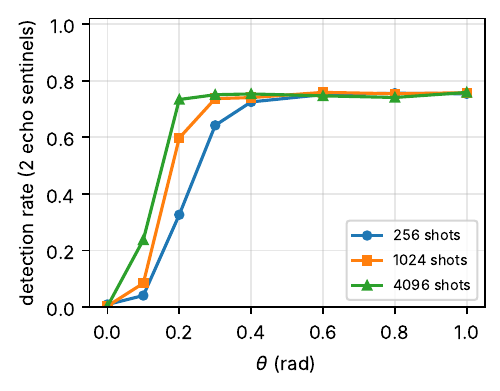}
\caption{E5 (D3). Left: detection rate per job at a 1\% false-alarm rate with 1024 shots, for a plain and a random-echo sentinel against a constant and the learned attack pattern. Right: two echo sentinels with different shot budgets. 4000 jobs per point.}
\label{fig:e5}
\end{figure}

D3 is evaluated with Eq.~(\ref{eq:ramsey}). Readout errors and $T_2$ times are drawn from the three calibration snapshots, a job lasts $p\times4~\mu$s, the residual phase drifts between jobs with a standard deviation of 0.05~rad, and $r=1$. As a consistency check on Eq.~(\ref{eq:ramsey}), we also simulated the full circuit with a noise-free sentinel qubit, and the two agreed to within $10^{-14}$. Thresholds were set for a 1\% false-alarm rate, and the measured false-alarm rates fell between 0.4\% and 0.8\%.

According to Fig.~\ref{fig:e5}, a plain sentinel easily catches an attacker that adds the same phase in every layer (98\% of the jobs at $\theta=0.2$ and all jobs from $\theta=0.3$ on). Against the learned pattern $(-1,0,+1)$, however, it is completely blind. The phases cancel, and the detection rate stays at the false-alarm level. An attacker aware of sentinels would therefore pick a pattern of this kind, and the random echo removes that option. A single echo sentinel detects 49--51\% of the attacked jobs for $\theta\ge0.4$, close to the expected 50\%, and two sentinels detect 74--76\%. To profit, an attacker has to repeat the attack over many jobs, and with two sentinels the chance of going unnoticed in $J$ consecutive jobs is $0.25^J$, or 1.6\% after three jobs. Shot count matters mostly for weak attacks: at $\theta=0.2$, two sentinels detect 33\%, 60\% and 73\% of the jobs with 256, 1024 and 4096 shots, respectively.

Evading the plain sentinel also comes at a cost for the attacker. On six instances at $\theta=1.0$, the constant pattern raised the selection probability of the target by only 0.026, against 0.060 for the learned pattern, and it is caught by both kinds of sentinel (for $p=3$ the sum $\sum_k\varepsilon_k s_k$ cannot be zero).

\subsection{E6: Cost and overall picture}\label{sec:e6}

\begin{table}[t]
\centering\small
\caption{What each Sentinel-Q layer achieves against NeighborSteer and what it costs ($n=6$ unless stated otherwise).}
\label{tab:summary}
\begin{tabularx}{\linewidth}{@{}l X X@{}}
\toprule
Layer & Effect in simulation & Cost \\
\midrule
D1 (BoS) & almost no steering for $n\le6$; gain below 0.01 at $n=10$ with 4096 shots; weak when shots $\ll$ feasible portfolios & about 4--14 ms of classical time per 4096-shot job ($n\le20$) \\
D2 (per-asset) & 73\% detection at $\theta=0.6$, 5\% false alarms ($k=3$); the full-TVD test only 7\% & $k$ times the shots, used as a random audit \\
D3 (echo sentinel) & plain sentinel blind to the learned pattern; echo about 50\% per job with one sentinel, about 75\% with two, $1-0.25^J$ over $J$ jobs & 1--2 idle buffer qubits per boundary, no extra shots, 2 H gates and secret X flips \\
\bottomrule
\end{tabularx}
\end{table}

Table~\ref{tab:summary} collects the results. As long as there are enough shots, D1 cancels the effect of the attack. D2 catches attacks that simple comparisons miss but costs extra shots, while D3 monitors every job at almost no cost. On two different computers D1 took 4--14~ms per 4096-shot job, which is negligible compared with the queue time of a quantum job.

\subsection{Discussion and limitations}\label{sec:discussion}

\paragraph{How strong does the attacker need to be?}
Our results require $\theta$ of roughly 0.2--0.6~rad per layer, which over a 4~$\mu$s layer corresponds to a switchable coupling of about 8--24~kHz. Gate-only hammering on IBM Eagle devices produces mostly phase errors \citep{q1070}, and QubitHammer reaches even non-adjacent qubits \citep{q1711}, so phases of this size seem plausible on chips with fixed couplers. Newer processors with tunable couplers, such as IBM Heron, reportedly suppress crosstalk strongly \citep{q1070}, and the attack would be much weaker there.

\paragraph{Limitations}
The market data are synthetic, the problems are small ($n\le10$), and the noise model omits SWAP overhead and idle errors. Crosstalk is modeled as a gate-level ZZ phase, whereas the pulse-level study in \citep{q1056} shows that the real effect depends on pulse timing and shape. Additional noise would flatten the output further, which makes MF easier to steer but also reduces how much control the attacker has. We also grant the attacker considerable knowledge, notably the asset-to-qubit mapping and the timing of the layers, without which the attack degrades into untargeted noise. The sentinel model assumes calibrated static couplings and a residual drift of 0.05~rad; a larger drift would raise the detection threshold. Lastly, rerunning the code on a second computer shifted the E3 results slightly (e.g., 0.67 instead of 0.63 for the clean MF share at $n=6$), but did not change the conclusions.

\paragraph{Ethics}
All experiments were carried out in simulation. We did not attack shared cloud hardware, since doing so would affect other users and violate the providers' terms of use.

% =====================================================================
\section{Conclusion and Future Work}\label{sec:conclusion}

Our simulations show that a tenant sitting next to the victim can use ZZ crosstalk to push a QAOA portfolio optimizer toward an asset it selects. With the attack, the target asset showed up in 97\% of the decoded portfolios rather than 62\%, and the output still stayed within ordinary run-to-run fluctuation. The choice of decoding rule turned out to be very important: picking the most frequent sample amplifies a small bias, while classically verifying every sample eliminates it, as long as enough shots are available. When this is not enough, Sentinel-Q adds two more defenses: a per-asset test across qubit placements, and sentinel qubits with secret echoes that the attacker is unable to cancel. A number of questions are still open. In future work, we intend to validate the crosstalk model on real hardware with co-tenants who have given consent, to study larger portfolios using real market data, and to look at attackers who randomize their own patterns as well.

% =====================================================================
\section*{CRediT authorship contribution statement}
\textbf{Emil Huseynov:} Conceptualization, Methodology (attack and sentinel design), Software, Investigation, Writing -- review \& editing. \textbf{Nihat Guliyev:} Conceptualization, Methodology (victim model and defenses D1--D2), Validation, Writing -- review \& editing. As required by the course, each reference ends with the name of the author who read and analyzed it (20 papers each).

\def\bibfont{\footnotesize}

\end{document}